\pdfoutput=1
\documentclass{article}

\usepackage[preprint]{cpal_2027}
\makeatletter\renewcommand{\@noticestring}{Preprint.}\makeatother

\usepackage{amsmath,amssymb,amsthm}
\usepackage{bm}
\usepackage{booktabs}
\usepackage{multirow}
\usepackage{graphicx}
\usepackage{url}
\usepackage{xcolor}
\usepackage{placeins}  \usepackage{tikz}  \usetikzlibrary{arrows.meta}
\usepackage{algorithm}
\usepackage{algpseudocode}
\usepackage[hidelinks,bookmarks=false]{hyperref}  

\newif\ifnotes \notestrue

\theoremstyle{remark}

\newcommand{\R}{\mathbb{R}}
\newcommand{\E}{\mathbb{E}}
\newcommand{\vx}{\mathbf{x}}
\newcommand{\vy}{\mathbf{y}}
\newcommand{\vz}{\mathbf{z}}
\newcommand{\vm}{\mathbf{m}}
\newcommand{\vn}{\mathbf{n}}

\newcommand{\vc}{\mathbf{c}}

\newcommand{\vb}{\mathbf{b}}

\newcommand{\vg}{\mathbf{g}}

\newcommand{\vzero}{\mathbf{0}}

\newcommand{\mA}{\mathbf{A}}
\newcommand{\mG}{\mathbf{G}}
\newcommand{\mI}{\mathbf{I}}
\newcommand{\mW}{\mathbf{W}}

\newcommand{\mJ}{\mathbf{J}}

\newcommand{\vdelta}{\bm{\delta}}

\DeclareMathOperator*{\argmin}{arg\,min}
\DeclareMathOperator{\prox}{prox}

\DeclareMathOperator{\diag}{diag}

\title{Fitting Fields-of-Experts Regularizers by Repeated Linear Solves}

\author{Youssef Haouchat \qquad Stanislas Ducotterd \qquad Michael Unser\\[2pt]
  Biomedical Imaging Group, EPFL, Lausanne, Switzerland}

\begin{document}

\maketitle

\begin{abstract}
Fields of experts (FoE) regularizers are formed by summing potentials applied to filtered images. In the context of
variational denoising, the FoE potentials are learned by bilevel optimization or unrolling, both of which are computationally expensive. For one-step denoisers, by contrast, optimal potentials
can be found in closed form by solving a linear system. We generalize this approach to
variational and multi-step FoE denoisers by alternating optimization, where the linear solve alternates with the
computation of the denoiser outputs. On the filters of existing FoE models, fitting takes seconds to minutes, and the
resulting denoisers match or outperform the original trained models. Because fitting is fast, the same procedure
scales to hundreds of untrained filters, matching FoE models with learned filters, and improves two recent
variational models (WCRR and MFoE) by adding new potentials on top of their existing ones.
\end{abstract}

\section{Introduction}

Modeling the density of natural images directly is difficult, because the number of samples needed grows exponentially with
image dimension. The responses of an image to a filter, by contrast, are easy to model. Their distribution is
one-dimensional and sampled at every pixel. For zero-mean filters, the shape of this distribution is nearly universal across
natural images, with a sharp peak at zero and heavy
tails~\citep{field1987relations,huang1999statistics,srivastava2002universal}.

This observation led to the fields of experts (FoE) model~\citep{roth2005fields,roth2009fields},
\begin{equation}\label{eq:foe}
    R(\mathbf x) = \sum_{k=1}^K \langle \mathbf 1, \phi_k( \mathbf W_k \mathbf x) \rangle,
\end{equation}
where $\mathbf x \in \mathbb R^n$ is the input image, $K$ is the number of potentials, $\mathbf W_k \in \mathbb R^{dn \times n}$ stacks $d$ convolution matrices, and
the potential $\phi_k\colon \mathbb R^d \to \mathbb R$ acts on the $d$ responses of the $k$th group of filters at each pixel. Many image regularizers take
this form, including total variation~\citep{rudin1992nonlinear}, which penalizes neighbor differences with the potential
$\phi_k=\lambda|\cdot|$ (anisotropic) or $\phi=\lambda\|\cdot\|$ on the difference pair (isotropic). More generally,
one seeks the filters and the potentials that best suit a dataset of images. The learning approaches
share~\eqref{eq:foe} but differ in their objective.

FRAME~\citep{zhu1997minimax,zhu1998filters} and the original
FoE~\citep{roth2005fields} fit the density $e^{-R(\cdot)}$ to natural images. FRAME matches the histograms of
the filter responses, and \citet{roth2005fields} maximize the likelihood by contrastive
divergence~\citep{hinton2002training}. As in subsequent maximum-likelihood
fits~\citep{gao2012how,lu2016learning,xie2016theory}, every step requires sampling from $e^{-R(\cdot)}$, which makes
training slow. Roth and Black then used the learned prior as a variational regularizer for denoising and
inpainting.

Another strategy is to train the regularizer for how it is used. Let $\vy=\vx+\sigma\vn$ be a noisy version of a clean
image $\vx$, with $\vn\sim\mathcal{N}(\vzero,\mI)$ independent of $\vx$. The regularizer, written $R_\sigma$ because it depends on the noise level, is trained so that the
output of the variational denoiser
\begin{equation}\label{eq:prox}
  \prox_{R_\sigma}(\vy)=\argmin_{\vz\in\R^n}\ \tfrac12\|\vz-\vy\|^2+R_\sigma(\vz)
\end{equation}
is as close as possible to $\vx$ on the training images~\citep{samuel2009learning,kunisch2013bilevel,chen2014insights}. This
yields a bilevel problem whose steps solve~\eqref{eq:prox} and differentiate the loss through the solution. Trained in this way, the convex ridge regularizer
(CRR)~\citep{goujon2023neural} reached the state of the art in denoising among convex models. It was thereafter extended to the
weakly convex (WCRR)~\citep{goujon2024learning,goujon2026data} and multivariate (MFoE)~\citep{ducotterd2025multivariate} cases. A related approach unrolls a few iterations of an iterative solver into a multi-step denoiser, giving each step
its own potentials and sometimes its own filters, as in active random fields (ARF)~\citep{barbu2009training}, cascades
of shrinkage fields (CSF)~\citep{schmidt2014shrinkage}, and trainable nonlinear reaction diffusion
(TNRD)~\citep{chen2017trainable}. Both bilevel and unrolled training are computationally expensive, because every
update of the potentials runs the denoiser on the training images and differentiates through it.

The functional $R_\sigma$ can also be used to specify a one-step denoiser through a single gradient step, $\vy-\nabla R_\sigma(\vy)$.
By Tweedie's formula~\citep{robbins1956empirical,miyasawa1961empirical,efron2011tweedie}, the posterior mean of $\vx$
given $\vy$ is $\vy+\sigma^2\nabla\log p_\sigma(\vy)$, where $p_\sigma$ is the density of $\vy$. Minimizing the mean
squared error of this one-step denoiser therefore fits $\nabla R_\sigma$ to $-\sigma^2\nabla\log p_\sigma$ without
knowing $p_\sigma$~\citep{vincent2011connection}. Products of Gaussian mixture experts~\citep{zach2024product} are FoE
models trained in this way by stochastic gradient descent.

Another line of work fits denoisers in closed form, without a model of the images~\citep{luisier2007new,blu2007sure,helor2008discriminative,raphan2008optimal}. Transform-domain denoising applies
a filter bank, maps each response with a scalar function, and reconstructs via a left inverse. When the scalar
functions are expanded on a basis, the denoiser is linear in the weights, and the weights with the lowest mean squared
error solve a linear system. For an orthonormal transform, the error decouples across coefficients, so the optimal
scalar functions are the coefficient-wise posterior means, as in Bayesian coring~\citep{simoncelli1996noise}. For a
tight frame, the canonical left inverse is proportional to the transpose. On one such frame, an overcomplete discrete
cosine transform (DCT), \citet{helor2008discriminative} jointly fit one piecewise-linear function per filter on
clean--noisy pairs. SURE-LET~\citep{luisier2007new,blu2007sure} and~\citet{raphan2008optimal} solve a similar linear system from the
noisy image alone. These methods yield a single-step denoiser, not a
multi-step or variational denoiser. They also require a left-invertible transform, which excludes the zero-mean filters of total
variation and most FoE models. For a FoE regularizer with fixed filters and potentials expanded on a basis, the
one-step denoiser $\vy-\nabla R_\sigma(\vy)$ applies the transposed filters rather than a left inverse. The
least-squares fit therefore reduces to a single linear system for any filter bank and for scalar as well as multivariate potentials,
coinciding with the transform-domain fit on a tight frame (Section~\ref{sec:mmse}).

In this paper, we generalize this linear-system approach from one-step denoisers to the variational and
multi-step denoisers of FoE models. Their outputs depend nonlinearly on the potentials. They satisfy, however, an
equation that is linear in the coefficients once the points at which the gradient of the regularizer is taken are
fixed. We therefore fit both denoisers with the same principle, which is to repeat the linear solve at their current
outputs. This needs no sampling and no stochastic gradient descent. Our main contributions are the following.
\begin{itemize}
  \item For the variational denoiser, the fit alternates the proximal step~\eqref{eq:prox} with the linear solve
        (Algorithm~\ref{alg:fit}),
        and nothing is differentiated through the solver (Section~\ref{sec:map}).
  \item For multi-step denoisers, the same solve fits each step at the outputs of the previous one, and all
        steps are then refined together (Section~\ref{sec:steps}).
  \item With hundreds of untrained filters, the fitted denoisers match FoE models with learned filters. On
        existing FoE filters, fitting takes seconds to minutes and the resulting denoisers match or outperform the
        trained models. The same method also improves WCRR and MFoE by adding potentials on groups of their filters
        (Section~\ref{sec:exp}).
\end{itemize}

Our code is available at \url{https://anonymous.4open.science/r/explicit-priors-64B2/}.

\section{Least-Squares Solve for Gradient-Step Denoisers}\label{sec:learning}\label{sec:mmse}

We first recall the least-squares fit for one gradient step, on which the fits of Sections~\ref{sec:map}
and~\ref{sec:steps} are built. For a given noise level $\sigma$, we consider a FoE regularizer $R_\sigma$ with fixed filters. Each potential $\phi_k$ applied to the $k$th group of filters is expanded on $B$ basis functions
$\beta_{k,m}\colon\R^d\to\R$ as
\begin{equation}\label{eq:reg}
  \phi_k(\vz)=\sum_{m}c_{k,m}\,\beta_{k,m}(\vz),
\end{equation}
with all coefficients stacked in $\vc\in\R^{KB}$. The gradient of the regularizer is then linear in $\vc$,
\begin{equation}\label{eq:grad}
  \nabla R_\sigma(\vy)=\sum_{k=1}^K\mW_k^\top\nabla\phi_k(\mW_k\vy)
  =\sum_{k=1}^K\sum_{m}c_{k,m}\,\mW_k^\top\nabla\beta_{k,m}(\mW_k\vy)=\mG(\vy)\,\vc,
\end{equation}
where $\mG(\vy)\in\R^{n\times KB}$. Its columns are the gradient fields of the regularizer,
\begin{equation}\label{eq:fields}
  \vg_{k,m}(\vy)=\mW_k^\top\nabla\beta_{k,m}(\mW_k\vy),
\end{equation}
on which every fit of this paper is built.

The one-step denoiser is
\begin{equation}\label{eq:mmse}
  D_{\vc}(\vy)=\vy-\nabla R_\sigma(\vy)=\vy-\mG(\vy)\,\vc,
\end{equation}
which is linear in $\vc$. With clean images $\vx$ and their noisy versions $\vy$, its mean squared error is
\begin{equation}\label{eq:mse}
  J(\vc)=\E\,\|D_{\vc}(\vy)-\vx\|^2=\E\,\|\mG(\vy)\,\vc-(\vy-\vx)\|^2,
\end{equation}
where the expectation is over the images of the dataset and the noise. Expanding the square gives
\begin{equation}\label{eq:normal}
  J(\vc)=\vc^\top\mA\,\vc-2\,\vb^\top\vc+\E\|\vy-\vx\|^2,
  \qquad
  \mA=\E\big[\mG(\vy)^\top\mG(\vy)\big],\quad\vb=\E\big[\mG(\vy)^\top(\vy-\vx)\big],
\end{equation}
a convex quadratic function whose minimizers solve the normal equations $\mA\vc=\vb$. The matrix $\mA\in\R^{KB\times KB}$ and the vector $\vb\in\R^{KB}$ are accumulated in one pass over the
data, at a cost that grows linearly with the number of images. The coefficients then follow from one linear
system, whose size only depends on the number of basis functions.

Both $\mA$ and $\vb$ are expectations of functions of a few filter responses, so they only involve low-dimensional
marginals of the noisy data. We have
\begin{equation}\label{eq:Amarg}
  A_{(k,m),(l,m')}=\E\,\big\langle\vg_{k,m}(\vy),\ \vg_{l,m'}(\vy)\big\rangle
  =\E\,\big\langle\nabla\beta_{k,m}(\mW_k\vy),\ \mW_k\mW_l^\top\nabla\beta_{l,m'}(\mW_l\vy)\big\rangle
\end{equation}
and $b_{k,m}=\E\,\langle\vg_{k,m}(\vy),\ \vy-\vx\rangle$. Since the $\mW_k$ are convolution matrices, $\mA$ and $\vb$ are cheap to compute. The matrix $\mW_k\mW_l^\top$ is itself
a convolution whose kernels are the cross-correlations of the filters of $\mW_k$ with those of $\mW_l$.
Each entry of $\mA$ is thus a sum, over the pairs of pixels whose filters overlap, of the products of
$\nabla\beta_{k,m}(\mW_k\vy)$ at one pixel and $\nabla\beta_{l,m'}(\mW_l\vy)$ at the other, weighted by the
cross-correlations of the filters and averaged over images. It therefore depends on the data only through the joint
distribution of the responses at two nearby pixels. When $\mW_k\mW_l^\top=\delta_{kl}\mI$, $\mA$ is block diagonal
and the fit recovers Bayesian coring~\citep{simoncelli1996noise}. Each potential then approximates
$-\sigma^2\log p_k$ up to a constant, where $p_k$ is the marginal density of the noisy responses of $\mW_k$.

The denoisers of the next two sections are not linear in $\vc$. Each of them, however, satisfies an equation that
is linear in $\vc$ once the points at which $\mG$ is evaluated are fixed, and their fits repeat the solve of this
section at these points.

\section{Variational Denoiser}\label{sec:map}

Most of the time, FoE models are used as regularizers, where the denoiser is
\begin{equation}\label{eq:map}
  \prox_{R_\sigma}(\vy)=\argmin_{\vz\in\R^n}\ \tfrac12\|\vz-\vy\|^2+R_\sigma(\vz).
\end{equation}
Its potentials are usually learned through the bilevel problem of the
introduction~\citep{samuel2009learning,kunisch2013bilevel,chen2014insights}. Let
\mbox{$\vm=\prox_{R_\sigma}(\vy)$}. The optimality condition of~\eqref{eq:map} at this point reads
\begin{equation}\label{eq:stat}
  \vy-\vm=\nabla R_\sigma(\vm)=\mG(\vm)\,\vc,
\end{equation}
which means that the mean squared error of the estimates can be expressed as
\begin{equation}\label{eq:maploss}
  \E\,\|\vm-\vx\|^2=\E\,\|\vy-\mG(\vm)\,\vc-\vx\|^2.
\end{equation}
If the estimates $\vm$ were known, the loss~\eqref{eq:maploss} would be a least-squares problem in $\vc$, solved by the
normal equations~\eqref{eq:normal} with the gradient fields at $\vm$. Since they depend on $\vc$, we treat them as a second
unknown and alternate between the two, as described in Algorithm~\ref{alg:fit}. At a fixed point, the coefficients are the
least-squares fit at their own estimates. This is not in general a minimizer of the loss~\eqref{eq:maploss}, because
the estimates also move with $\vc$.

\begin{algorithm}[t]
  \caption{Fit of the regularizer of the variational denoiser}\label{alg:fit}
  \begin{algorithmic}[1]
    \State $\vc_0\gets$ initial coefficients
    \For{$t=0,1,2,\dots$}
      \State $\vm_t\gets\prox_{R_\sigma}(\vy)$ with the coefficients $\vc_t$, for every image of the dataset
      \State $\mA_t\gets\E\big[\mG(\vm_t)^\top\mG(\vm_t)\big]$ and $\vb_t\gets\E\big[\mG(\vm_t)^\top(\vy-\vx)\big]$
      \State $\vc_{t+1}\gets$ solution of $\mA_t\vc=\vb_t$
    \EndFor
  \end{algorithmic}
\end{algorithm}

\section{Multi-Step Denoisers}\label{sec:steps}

A multi-step denoiser replaces the proximal step by $S$ gradient steps,
\begin{equation}\label{eq:steps}
  \vz_s=\vz_{s-1}-\mG(\vz_{s-1})\,\vc_s,\qquad s=1,\dots,S,\qquad\vz_0=\vy,
\end{equation}
where each step has its own coefficients $\vc_s$, as in shrinkage fields~\citep{schmidt2014shrinkage} and trainable
nonlinear reaction diffusion~\citep{chen2017trainable}. The steps can also have their own filters, in which case
$\mG$ depends on $s$.

We fit the steps one after the other. Once $\vz_{s-1}$ is computed, the output $\vz_s$ is linear in $\vc_s$, so
step $s$ is fitted by the linear solve of Section~\ref{sec:mmse}, taken at $\vz_{s-1}$,
\begin{equation}\label{eq:stepfit}
  \mA_s\vc_s=\vb_s,\qquad\mA_s=\E\big[\mG(\vz_{s-1})^\top\mG(\vz_{s-1})\big],\quad
  \vb_s=\E\big[\mG(\vz_{s-1})^\top(\vz_{s-1}-\vx)\big].
\end{equation}
Since $\vc_s=\vzero$ leaves the output unchanged, the error cannot increase from one step to the next.

The solve~\eqref{eq:stepfit} fits each step as if it were the last one. It is exact for the last step. For an
earlier step, it ignores how the later steps transform the correction. Let $\mJ_s$ be the Jacobian of $\vz_s$ with
respect to $\vz_{s-1}$. To first order, a change $\vdelta_s$ of the coefficients $\vc_s$ changes the last output by
$-\mJ_S\cdots\mJ_{s+1}\,\mG(\vz_{s-1})\,\vdelta_s$. The solve~\eqref{eq:stepfit} replaces the matrix
$\mJ_S\cdots\mJ_{s+1}$ by the identity. With a few steps,
this matrix costs one backward pass, so we keep it. Starting from the solves~\eqref{eq:stepfit}, taken one step after
the other, we solve
\begin{equation}\label{eq:joint}
  \min_{\vdelta_1,\dots,\vdelta_S}\
  \E\,\Big\|\vz_S-\vx-\sum_{s=1}^S\mJ_S\cdots\mJ_{s+1}\,\mG(\vz_{s-1})\,\vdelta_s\Big\|^2,
\end{equation}
which is a least-squares problem in the coefficients of all steps. We replace every $\vc_s$ by $\vc_s+\vdelta_s$,
compute the outputs again and repeat. This iteration is the Gauss--Newton method for the error of the last output, and
for $S=1$ the problem~\eqref{eq:joint} is the fit of Section~\ref{sec:mmse}. Appendix~\ref{sec:impl} gives the solver.

\section{Experiments}\label{sec:exp}

Unless stated otherwise, we fit on the 400 images of BSDS500~\citep{arbelaez2011contour} and test on the 68 images of
BSD68~\citep{martin2001database}. Pixel values lie in $[0,1]$ and noise levels are in units of $1/255$. The noise level is $\sigma=25$ unless stated otherwise. For $d=1$, the
potentials are expanded on quadratic B-splines,
\begin{equation}\label{eq:basis}
  \beta_{k,m}(z)=\beta^2\Big(\frac{z}{s_k}-m\Big),\qquad
  \beta^2(z)=\begin{cases}\frac34-z^2, & |z|\le\frac12,\\[2pt]
  \frac12\big(|z|-\frac32\big)^2, & \frac12\le|z|\le\frac32,\\[2pt]
  0, & \text{otherwise},\end{cases}
\end{equation}
where $m$ runs from $-N$ to $N$, with $N=28$. The spacing of the knots is $s_k=1.05\,q_{0.999}(|\mW_k\vy|)/N$, with
$q_{0.999}$ the 99.9th percentile over all pixels of the noisy images of the dataset, so that almost all responses lie on the
grid. The derivative of the potentials is linear beyond the grid.

\subsection{Control Experiments}\label{sec:control}

We first check that Algorithm~\ref{alg:fit} recovers a known regularizer $R^\star$ from the outputs of its
variational denoiser alone. The inputs are noisy versions $\vy$ of training images, and the targets are the outputs
$\prox_{R^\star}(\vy)$ of~\eqref{eq:map}, which replace the clean images $\vx$. We run Algorithm~\ref{alg:fit} on
these pairs with the filters of $R^\star$ and one potential per filter, starting from zero potentials. We use two
regularizers $R^\star$. The first is the trained WCRR~\citep{goujon2024learning}, with its 60 filters. The second has
synthetic potentials on the 20 filters of WCRR that carry most of its energy. Most of these potentials increase with
the absolute value of the response, and six of them have several local minima.

\begin{figure}[t]
  \centering
  \includegraphics[width=\linewidth]{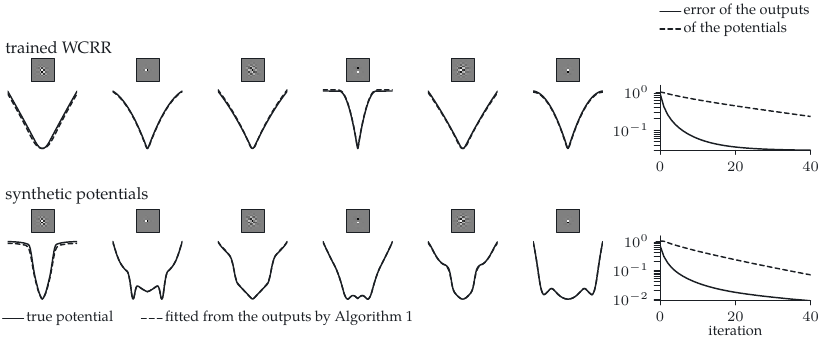}
  \caption{Control experiments: true and fitted potentials, and errors along the iterations.}
  \label{fig:varfit}
\end{figure}

Figure~\ref{fig:varfit} shows two errors along the iterations: the root-mean-square error of the estimates against
the targets, in units of $\sigma$, and the relative error of the derivatives of the potentials, weighted by the
distribution of the responses. For WCRR, after 40 iterations on 360 images, which take 3 minutes, the first error
decreases from $0.91\,\sigma$ to $0.03\,\sigma$ and the second from 1 to 0.23. The second comes mostly from the jump
of the derivative at zero, which our basis smooths. For the synthetic potentials, fitted on 240 images without
constraint on their shape, the errors reach $0.009\,\sigma$ and 0.07. In both cases, the fitted potentials coincide
with the true ones on the range of the filter responses.

\subsection{Classic Filter Banks}\label{sec:banks}

We take three kinds of classic filter banks, namely the finite differences of total variation (TV), the first-
and second-order differences of second-order total generalized variation (TGV)~\citep{bredies2010total}, and
DCT bases of growing size~\citep{unser1986local}. For each
bank, we fit the potentials for one gradient step, for two steps and for the variational denoiser, and compare
their PSNR with that of the absolute value, whose weight is tuned
on held-out images. The absolute value and the fitted regularizers are used in~\eqref{eq:map}, solved
to convergence. For two steps, the two sets of
potentials are fitted together as in Section~\ref{sec:steps}. 
Table~\ref{tab:banks} gives the results.

\begin{figure}[t]
  \centering
  \includegraphics[width=\linewidth]{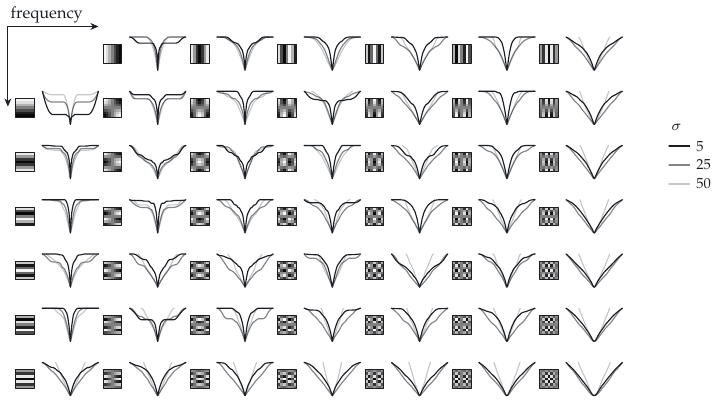}
  \caption{Fitted variational potentials of the DCT $7\times7$.}
  \label{fig:banks}
\end{figure}

\begin{table}[t]
  \caption{PSNR (dB) on BSD68 for classic filter banks.}
  \label{tab:banks}
  \centering
  \small
  \begin{tabular}{@{}lccccc@{}}
    \toprule
                                        &         & absolute value & \multicolumn{3}{c}{fitted (ours)} \\
    \cmidrule(lr){3-3}\cmidrule(l){4-6}
    filter bank                         & filters & variational & one step & two steps & variational \\
    \midrule
    finite differences (TV)             & 2      & 27.39          & 25.69          & 26.92           & 27.47 \\
    first- and second-order differences & 5       & 27.71          & 26.52          & 27.34           & 27.89 \\
    DCT $3\times3$                      & 9       & 27.74          & 27.55          & 27.92           & 28.28 \\
    DCT $5\times5$                      & 25      & 27.71          & 28.07          & 28.29           & 28.49 \\
    DCT $7\times7$                      & 49      & 27.63          & 28.16          & 28.35           & 28.49 \\
    \bottomrule
  \end{tabular}
\end{table}

The fitted regularizers match or outperform every other method of Table~\ref{tab:banks} on every bank.
Figure~\ref{fig:banks} shows the fitted variational potentials of the 48 zero-mean filters of the DCT
$7\times7$ at the noise levels $\sigma=5$, 25 and 50, each rescaled to a maximum of 1. Like the absolute value, they have a sharp minimum at zero. Away
from zero, they flatten, and they flatten more at lower noise levels.

\subsection{Trained Models}
We now take FoE models trained using other frameworks. Each of them denoises either with a fixed number of steps or by
solving the variational problem~\eqref{eq:map}. We keep each model as it is and only replace its potentials with our closed-form fit.

PoGMDM~\citep{zach2024product} is used in one gradient step. ARF~\citep{barbu2009training} takes four gradient steps,
all sharing the same 13 filters. It applies the same fixed function to every filter response, the one of the
Student-$t$ experts of~\citet{roth2009fields}. We instead fit one function per filter and per step.

TNRD~\citep{chen2017trainable} and CSF~\citep{schmidt2014shrinkage} take five steps, each with its own filters. Each
step of TNRD is a gradient step that also subtracts $\lambda_s(\vz_{s-1}-\vy)$, and we fit the weight $\lambda_s$ with
the potentials. Each step of CSF applies one shrinkage function to each filter response and ends with a linear filter,
so its output is still linear in these functions.

For ARF, TNRD and CSF, we first fit one step after the other. The first step is fitted by one solve, so that its
output is closest to the clean image. The second step is then fitted in the same way on the outputs of the first, and
so on until the last step. Each step is thus fitted as if it were the last one. Starting from this fit, we then fit all
steps together for the error of the last output, as in Section~\ref{sec:steps}, with four linearizations. Each
linearized problem has the coefficients of all steps as unknowns and is solved by conjugate gradients
(Appendix~\ref{sec:impl}).

WCRR~\citep{goujon2024learning} and MFoE~\citep{ducotterd2025multivariate} are regularizers of the variational problem~\eqref{eq:map}. There we fit the
potentials with Algorithm~\ref{alg:fit}. For WCRR we fit one function per
filter. For MFoE we keep its filters and its groups of four filters. We fit one function per filter and one function
of the four responses of each group, a spline on a four-dimensional grid. This spline is a tensor product of
quadratic B-splines described in \eqref{eq:basis} with six intervals per axis, so it has $8^4$ coefficients. Along each axis the grid is uniform in
$\operatorname{asinh}(u/0.02)$, where $u$ is the response of the filter divided by $s_k$ and clipped to $[-1,1]$, so
the cells are finest near zero.

The PSNR of each model is reported in Table~\ref{tab:models} with its trained potentials and with ours. All values are our
runs on the same noisy images, with the published weights for the trained models. With the same filters, our fit
matches or outperforms the trained potentials of every model except MFoE, where it is 0.02~dB below. This can be explained by having only 8 coefficients per dimension.
With $7\times7$ filters, the fit one step after the other is 0.08~dB below the trained TNRD and 0.04~dB below the
trained CSF, and the joint fit closes this gap. The joint fit is also within 0.01~dB of the other released TNRD
models, with $9\times9$ filters, $5\times5$ filters or with eight steps. A one-step fit is one linear solve, and
the fits of the regularizers repeat the linear solve 20 to 40 times. Section~\ref{sec:numbers} gives the results at other noise levels.

\begin{figure}[t]
  \centering
  \includegraphics[width=\linewidth]{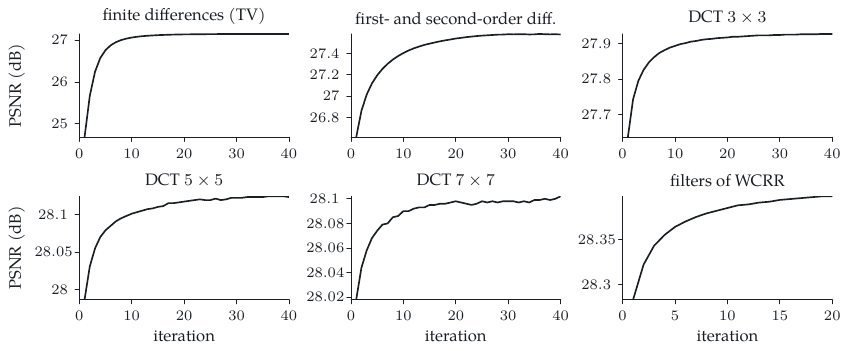}
  \caption{PSNR on held-out images along the iterations of Algorithm~\ref{alg:fit}.}
  \label{fig:conv}
\end{figure}

Figure~\ref{fig:conv} shows the PSNR of the estimates on the 40 held-out images along the iterations of
Algorithm~\ref{alg:fit}, for the variational fits of Tables~\ref{tab:banks} and~\ref{tab:models} with one potential per
filter. It increases quickly and levels off after 10 to 20 iterations, up to fluctuations of at most 0.003~dB.

In summary, our closed-form fit can replace the training of the potentials. Given the filters of a trained model, it
reaches the performance of that model in seconds to minutes. The filters themselves, however, still come from
training. In the next section, we remove this dependence. We take a large bank of explicit filters, add experts on
groups of filters, and show that the same fit is then on par with the trained models.
\begin{table}[t]
  \caption{PSNR (dB) on BSD68 with the trained potentials and with our fit.}
  \label{tab:models}
  \centering
  \small
  \begin{tabular}{@{}c@{\hspace{6pt}}lcccc@{}}
    \toprule
      &                              &             & \multicolumn{2}{c}{potentials} & \\
    \cmidrule(lr){4-5}
      & model                        & filters     & original & our fit & fit time \\
    \midrule
    \smash{\raisebox{-1.5\normalbaselineskip}{\rotatebox[origin=c]{90}{steps}}}
      & PoGMDM, 1 step         & 224         & 27.56   & 28.36   & 12~s \\
      & ARF, 4 steps           & 13          & 28.24   & 28.39   & 11~s \\
      & CSF, 5 steps           & $5\times48$ & 28.74   & 28.75   & 160~s \\
      & TNRD, 5 steps          & $5\times48$ & 28.93   & 28.92   & 34~s \\
    \midrule
    \smash{\raisebox{-0.5\normalbaselineskip}{\rotatebox[origin=c]{90}{var.}}}
      & WCRR                        & 60          & 28.70   & 28.71   & 88~s \\
      & MFoE                         & 60          & 28.85   & 28.83   & 18~min \\
    \bottomrule
  \end{tabular}
\end{table}

\begin{table}[t]
  \caption{PSNR (dB) with 482 untrained filters.}
  \label{tab:explicit}
  \centering
  \small
  \begin{tabular}{@{}lccc@{}}
    \toprule
    denoiser & BSD68 & Set12 & fit time \\
    \midrule
    1 step  & 28.79 & 29.88 & 1.2~min \\
    2 steps & 28.90 & 30.07 & 2.3~min \\
    5 steps & 28.95 & 30.13 & 5.7~min \\
    \midrule
    variational & 28.91 & 30.06 & 62~min \\
    \bottomrule
  \end{tabular}
\end{table}

\subsection{Large Filter Banks and Group Experts}\label{sec:limit}
We now take hundreds of untrained filters, many more than in the classic banks. They are Gabor filters~\citep{daugman1985uncertainty}, derivatives of
Gaussians and DCT filters. A greedy rule picks 482 of them in a pool of 3239 with the same linear system. We describe
this rule in Appendix~\ref{sec:greedy}. The model is the FoE~\eqref{eq:foe} with
one expert per filter and one expert per group of filters. We sort the distinct filters by frequency and split the list into
groups of 2, 3, 4, 6, 8, 12, 16 and 24. The potential of a group depends only on the norm
of its whitened responses, $\phi_k(\vz)=\rho_k(\|\bm{C}_k^{-1/2}\vz\|)$, where $\bm{C}_k$ is the covariance of the
responses of the group. This approach is inspired by the elliptical densities of~\citet{lyu2009nonlinear}. The fit is
still one linear solve.

We use a multi-step denoiser, and each step is fitted on the output of the previous one. From the second step
on, each step also has a term that pulls the estimate towards the noisy image, as in TNRD. A step is kept only if it
lowers the error on held-out images. Table~\ref{tab:explicit} gives this model with one, two and five steps. On BSD68
and Set12~\citep{zhang2017beyond}, the PSNR grows with the number of steps. One step is ahead of the trained WCRR, two steps are ahead of MFoE, and five steps are on par with
TNRD (Table~\ref{tab:models}). The last row of Table~\ref{tab:explicit} is the variational denoiser with the same filters and the same
experts on groups, fitted with Algorithm~\ref{alg:fit}. It is at the level of two steps and ahead of the trained WCRR and
MFoE.

The experts on groups of filters also improve the trained models. We add them to the filters of WCRR and of MFoE and fit all the potentials with Algorithm~\ref{alg:fit}. On BSD68, WCRR goes from 28.70 to
28.86~dB and MFoE from 28.85 to 28.88~dB.

\begin{figure}[t]
  \centering
  \includegraphics[width=\linewidth]{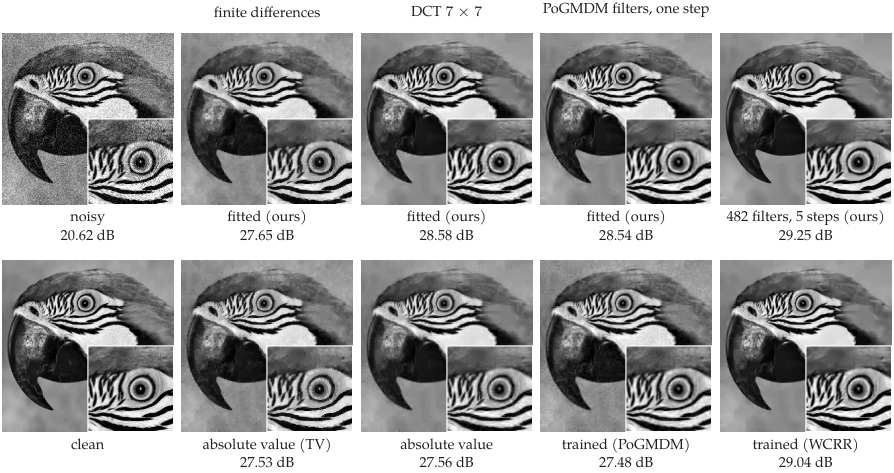}
  \caption{Denoising of a Set12 image: ours (top) and existing models (bottom).}
  \label{fig:denoise}
\end{figure}

Figure~\ref{fig:denoise} shows an image denoised by several of these models. In each column, the top image uses our
fitted potentials and the bottom image an existing model, with the same filters in the first three columns. The last
column compares the five steps on the 482 filters with the trained WCRR. Each image comes with a zoom and its PSNR.

\subsection{Other Noise Levels}\label{sec:numbers}

Table~\ref{tab:sigmas} repeats the fits of Tables~\ref{tab:models} and~\ref{tab:explicit} at $\sigma=5$, 15 and
50. Each trained model is taken with its released weights for the noise level, when they exist. At $\sigma=50$, the
potentials of the fitted regularizers are constant beyond the grid. Otherwise, the fitted regularizer is not bounded from below.

\begin{table}[t]
  \caption{PSNR (dB) on BSD68 at four noise levels.}
  \label{tab:sigmas}
  \centering
  \small
  \setlength{\tabcolsep}{4pt}
  \begin{tabular}{@{}lcccccccc@{}}
    \toprule
                    & \multicolumn{2}{c}{$\sigma=5$} & \multicolumn{2}{c}{$\sigma=15$} & \multicolumn{2}{c}{$\sigma=25$} & \multicolumn{2}{c}{$\sigma=50$} \\
    \cmidrule(lr){2-3}\cmidrule(lr){4-5}\cmidrule(lr){6-7}\cmidrule(l){8-9}
    model           & original & ours & original & ours & original & ours & original & ours \\
    \midrule
    PoGMDM, 1 step  & 36.73 & 37.53 & 30.07 & 30.93 & 27.56 & 28.36 & 24.74 & 25.38 \\
    ARF, 4 steps    & --    & 37.40$^1$ & 30.74 & 30.93 & 28.24 & 28.39 & 25.16 & 25.46 \\
    CSF, 5 steps    & --    & 37.56$^1$ & 31.25 & 31.28 & 28.74 & 28.75 & --    & 25.81$^2$ \\
    TNRD, 5 steps   & 37.74 & 37.73 & 31.42 & 31.42 & 28.93 & 28.92 & 25.96 & 25.96 \\
    WCRR            & 37.67 & 37.67 & 31.22 & 31.22 & 28.70 & 28.71 & --$^3$ & 25.76 \\
    MFoE            & 37.65 & 37.71 & 31.32 & 31.33 & 28.85 & 28.83 & 25.93 & 25.87 \\
    \midrule
    482 filters, 1 step        & \multicolumn{2}{c}{37.75} & \multicolumn{2}{c}{31.32} & \multicolumn{2}{c}{28.79} & \multicolumn{2}{c}{25.84} \\
    482 filters, 2 steps        & \multicolumn{2}{c}{37.78} & \multicolumn{2}{c}{31.39} & \multicolumn{2}{c}{28.90} & \multicolumn{2}{c}{25.97} \\
    482 filters, 5 steps        & \multicolumn{2}{c}{37.79} & \multicolumn{2}{c}{31.43} & \multicolumn{2}{c}{28.95} & \multicolumn{2}{c}{26.03} \\
    \bottomrule
  \end{tabular}

  \smallskip
  \parbox{0.95\linewidth}{\footnotesize $^1$No weights are released for $\sigma=5$, we fit on the filters for
    $\sigma=15$. $^2$No weights are released for $\sigma=50$, we fit on the filters for $\sigma=25$. $^3$The released
    model covers noise levels up to $\sigma=30$.}
\end{table}

\section{Conclusion}\label{sec:conclusion}

With fixed filters, the regularizer of a variational FoE denoiser can be fitted by linear solves alone. The linear
solve of the one-step fit alternates with the proximal step. Multi-step denoisers are fitted by the same solve at the outputs of the previous step, and then refined together. These fits need no sampling and no stochastic
gradient descent, and they take seconds to minutes.

With the filters of existing models, the fitted potentials match the trained ones. With enough standard filters
and experts on groups of filters, the fitted denoisers match trained FoE models without learning the
filters.

The price is that the filters are fixed. The fit says nothing about them, and learning them requires an outer loop.
Our experiments are limited to denoising. The fitted regularizers apply to other inverse problems
with a different data-fitting term in~\eqref{eq:map}, and we leave these for future work.

\FloatBarrier

\appendix
\section{Implementation Details}\label{sec:impl}

\textbf{Data.} We compute $\mA$ and $\vb$ on 360 of the 400 images of BSDS500 and hold out the other 40 to choose
the regularization. For the multi-step denoisers of Section~\ref{sec:limit}, these numbers are 340 and 44.

\textbf{Basis.} The potentials are even. For $d=1$, they are expanded on the quadratic B-splines~\eqref{eq:basis},
whose knots are uniform. Our code uses a variant of this basis with 28 knots per potential, spaced geometrically
between 0.002 and 1 times the end of the grid. Its cells are finer near zero, where the potentials vary most.

\textbf{Linear solve.} Every linear solve has an L2 regularization on the coefficients,
\begin{equation}\label{eq:l2}
  \big(\mA+\lambda\,\diag(\mA)\big)\,\vc=\vb,
\end{equation}
and is solved by a Cholesky factorization in double precision. We take the weight $\lambda\in\{10^{-8},10^{-7},\dots,10^{-3}\}$
with the lowest objective on the held-out images.

\textbf{Roughness penalty.} The linear solves~\eqref{eq:l2} have a second penalty,
\begin{equation}
  \big(\mA+\lambda\,\diag(\mA)+\mu\,\mathbf{P}\big)\,\vc=\vb,
  \qquad
  \vc^\top\mathbf{P}\,\vc=\sum_{k}\sum_{j}\big(\phi_k''(t_j^+)-\phi_k''(t_j^-)\big)^2,
\end{equation}
where the $t_j$ are the knots. The second derivative of a quadratic spline is constant between two knots, and the
penalty sums the squares of its jumps. We scale $\mathbf{P}$ to the trace of $\mA$ and take
$\mu\in\{0,1,10,\dots,10^{4}\}$. The experts on groups of filters have their own weight. All the weights are chosen on the held-out images. The fits barely need this penalty. Without it, the one-step fit of Section~\ref{sec:limit} loses
0.01~dB.

\textbf{Fit of the regularizer.} We compute the estimates $\mathbf m_t$ of Algorithm~\ref{alg:fit} by accelerated
gradient descent with a fixed step, in 100 iterations at its first iteration and in 15 iterations afterwards, each
time from the previous estimates. In the control experiments with WCRR, the potentials are
nondecreasing in the absolute value of the response, and the weights of the linear solve are fixed to
$\lambda=10^{-8}$ and $\mu=0.1$. With the synthetic potentials, the potentials are free except for a nonnegative
slope beyond the grid, $\mu=10^{-3}$, and every estimate is computed from the noisy image. Otherwise, the initial coefficients of Algorithm~\ref{alg:fit} minimize~\eqref{eq:maploss} with $\vm$ set to the outputs of the one-step denoiser of Section~\ref{sec:mmse}. The algorithm runs for 40 iterations on the classic filter banks and for 20 iterations on
the filters of WCRR. On the filters of MFoE, it runs for 20 iterations with one potential per filter, then for 8 iterations
with the four-dimensional splines. The percentile that sets the grid is taken on the responses of the outputs of the one-step denoiser. With the experts on
groups of filters (Section~\ref{sec:limit}), the potentials are constant beyond the grid, which keeps the regularizer
bounded from below. On the 482 filters, the algorithm runs for 20 iterations with one potential per filter, then for 10
iterations with the experts on groups. The potentials of the filters are constrained to be nondecreasing in the absolute
value of the response, and those of the groups are free.

\textbf{Joint fit of several steps.} We solve~\eqref{eq:joint} by conjugate gradients, so its matrix is never formed. One iteration costs one forward and one backward pass through the steps. The preconditioner is made of the matrices $\mA_s$ of~\eqref{eq:stepfit}. We run 12 iterations of conjugate gradients per linearization for ARF
and TNRD. For CSF, we run 40 iterations and add to the matrix of each step 0.1 times its diagonal.

\section{Greedy Selection of the Filters}\label{sec:greedy}

The pool contains 3239 filters with zero mean and unit norm. They are Gabor filters with 6 wavelengths from 2.5
to 14 pixels, 3 elongations and 2 phases, derivatives of Gaussians of orders 1 to 4 at 7 scales from 0.6 to 4.8
pixels, the Laplacians of Gaussians at the same scales, and the DCT filters of sizes 3, 5, 7 and 9. Every Gabor
filter and every derivative comes with its 8 rotations by $90^\circ$ and flips. These 8 filters form one candidate
and share one potential. The pool thus has 384 candidates of 8 filters and 167 candidates of one filter.

The selection is greedy and targets the one-step fit at $\sigma=25$. We compute the matrix $\mA$ and the
vector $\vb$ of the whole pool once and use no image afterwards. Let $\mathcal{S}$ be the selected set,
$\mA_{\mathcal{S}\mathcal{S}}$ and $\vb_{\mathcal{S}}$ the blocks of $\mA$ and $\vb$ for its coefficients, and
$\vc_{\mathcal{S}}=\mA_{\mathcal{S}\mathcal{S}}^{-1}\vb_{\mathcal{S}}$ its fit. For a candidate $g$ with $n_g$
filters, $\mathbf{r}_g=\vb_g-\mA_{g\mathcal{S}}\vc_{\mathcal{S}}$ is the correlation of its gradient fields with the
error of the current denoiser. We start from the empty set and add the candidate with the largest
\begin{equation}
  \frac{1}{n_g}\,\mathbf{r}_g^\top\mA_{gg}^{-1}\,\mathbf{r}_g,
\end{equation}
which is the decrease of $J$ in~\eqref{eq:normal} per filter when only the potential of $g$ is fitted to this
error. We then fit all the coefficients of the new set again. We stop at the first set with at least 480 filters. It
has 48 candidates of 8 filters and 98 single filters, which makes 482 filters. Of these, 262 are distinct, because
symmetric filters coincide with some of their rotations and flips. The models of Section~\ref{sec:limit} are fitted
from scratch on these filters.


\begin{thebibliography}{39}
\providecommand{\natexlab}[1]{#1}
\providecommand{\url}[1]{\texttt{#1}}
\expandafter\ifx\csname urlstyle\endcsname\relax
  \providecommand{\doi}[1]{doi: #1}\else
  \providecommand{\doi}{doi: \begingroup \urlstyle{rm}\Url}\fi

\bibitem[Field(1987)]{field1987relations}
David~J. Field.
\newblock Relations between the statistics of natural images and the response
  properties of cortical cells.
\newblock \emph{Journal of the Optical Society of America A}, 4\penalty0
  (12):\penalty0 2379--2394, 1987.
\newblock \doi{10.1364/JOSAA.4.002379}.

\bibitem[Huang and Mumford(1999)]{huang1999statistics}
Jinggang Huang and David Mumford.
\newblock Statistics of natural images and models.
\newblock In \emph{IEEE Conference on Computer Vision and Pattern Recognition
  (CVPR)}, pages 541--547, 1999.
\newblock \doi{10.1109/CVPR.1999.786990}.

\bibitem[Srivastava et~al.(2002)Srivastava, Liu, and
  Grenander]{srivastava2002universal}
Anuj Srivastava, Xiuwen Liu, and Ulf Grenander.
\newblock Universal analytical forms for modeling image probabilities.
\newblock \emph{IEEE Transactions on Pattern Analysis and Machine
  Intelligence}, 24\penalty0 (9):\penalty0 1200--1214, 2002.
\newblock \doi{10.1109/TPAMI.2002.1033212}.

\bibitem[Roth and Black(2005)]{roth2005fields}
Stefan Roth and Michael~J. Black.
\newblock Fields of experts: A framework for learning image priors.
\newblock In \emph{IEEE Conference on Computer Vision and Pattern Recognition
  (CVPR)}, volume~2, pages 860--867, 2005.
\newblock \doi{10.1109/CVPR.2005.160}.

\bibitem[Roth and Black(2009)]{roth2009fields}
Stefan Roth and Michael~J. Black.
\newblock Fields of experts.
\newblock \emph{International Journal of Computer Vision}, 82\penalty0
  (2):\penalty0 205--229, 2009.

\bibitem[Rudin et~al.(1992)Rudin, Osher, and Fatemi]{rudin1992nonlinear}
Leonid~I. Rudin, Stanley Osher, and Emad Fatemi.
\newblock Nonlinear total variation based noise removal algorithms.
\newblock \emph{Physica D: Nonlinear Phenomena}, 60\penalty0 (1--4):\penalty0
  259--268, 1992.
\newblock \doi{10.1016/0167-2789(92)90242-F}.

\bibitem[Zhu et~al.(1997)Zhu, Wu, and Mumford]{zhu1997minimax}
Song~Chun Zhu, Ying~Nian Wu, and David Mumford.
\newblock Minimax entropy principle and its application to texture modeling.
\newblock \emph{Neural Computation}, 9\penalty0 (8):\penalty0 1627--1660, 1997.
\newblock \doi{10.1162/neco.1997.9.8.1627}.

\bibitem[Zhu et~al.(1998)Zhu, Wu, and Mumford]{zhu1998filters}
Song~Chun Zhu, Ying~Nian Wu, and David Mumford.
\newblock Filters, random fields and maximum entropy ({FRAME}): Towards a
  unified theory for texture modeling.
\newblock \emph{International Journal of Computer Vision}, 27\penalty0
  (2):\penalty0 107--126, 1998.
\newblock \doi{10.1023/A:1007925832420}.

\bibitem[Hinton(2002)]{hinton2002training}
Geoffrey~E. Hinton.
\newblock Training products of experts by minimizing contrastive divergence.
\newblock \emph{Neural Computation}, 14\penalty0 (8):\penalty0 1771--1800,
  2002.
\newblock \doi{10.1162/089976602760128018}.

\bibitem[Gao and Roth(2012)]{gao2012how}
Qi~Gao and Stefan Roth.
\newblock How well do filter-based {MRFs} model natural images?
\newblock In \emph{Pattern Recognition (DAGM/OAGM)}, volume 7476 of
  \emph{Lecture Notes in Computer Science}, pages 62--72, 2012.
\newblock \doi{10.1007/978-3-642-32717-9_7}.

\bibitem[Lu et~al.(2016)Lu, Zhu, and Wu]{lu2016learning}
Yang Lu, Song-Chun Zhu, and Ying~Nian Wu.
\newblock Learning {FRAME} models using {CNN} filters.
\newblock In \emph{Proceedings of the AAAI Conference on Artificial
  Intelligence}, volume~30, pages 1902--1910, 2016.
\newblock \doi{10.1609/aaai.v30i1.10238}.

\bibitem[Xie et~al.(2016)Xie, Lu, Zhu, and Wu]{xie2016theory}
Jianwen Xie, Yang Lu, Song-Chun Zhu, and Ying~Nian Wu.
\newblock A theory of generative {ConvNet}.
\newblock In \emph{Proceedings of the 33rd International Conference on Machine
  Learning}, volume~48 of \emph{Proceedings of Machine Learning Research},
  pages 2635--2644, 2016.

\bibitem[Samuel and Tappen(2009)]{samuel2009learning}
Kegan G.~G. Samuel and Marshall~F. Tappen.
\newblock Learning optimized {MAP} estimates in continuously-valued {MRF}
  models.
\newblock In \emph{IEEE Conference on Computer Vision and Pattern Recognition
  (CVPR)}, pages 477--484, 2009.
\newblock \doi{10.1109/CVPR.2009.5206774}.

\bibitem[Kunisch and Pock(2013)]{kunisch2013bilevel}
Karl Kunisch and Thomas Pock.
\newblock A bilevel optimization approach for parameter learning in variational
  models.
\newblock \emph{SIAM Journal on Imaging Sciences}, 6\penalty0 (2):\penalty0
  938--983, 2013.
\newblock \doi{10.1137/120882706}.

\bibitem[Chen et~al.(2014)Chen, Ranftl, and Pock]{chen2014insights}
Yunjin Chen, Ren{\'e} Ranftl, and Thomas Pock.
\newblock Insights into analysis operator learning: From patch-based sparse
  models to higher order {MRFs}.
\newblock \emph{IEEE Transactions on Image Processing}, 23\penalty0
  (3):\penalty0 1060--1072, 2014.
\newblock \doi{10.1109/TIP.2014.2299065}.

\bibitem[Goujon et~al.(2023)Goujon, Neumayer, Bohra, Ducotterd, and
  Unser]{goujon2023neural}
Alexis Goujon, Sebastian Neumayer, Pakshal Bohra, Stanislas Ducotterd, and
  Michael Unser.
\newblock A neural-network-based convex regularizer for inverse problems.
\newblock \emph{IEEE Transactions on Computational Imaging}, 9:\penalty0
  781--795, 2023.
\newblock \doi{10.1109/TCI.2023.3306100}.

\bibitem[Goujon et~al.(2024)Goujon, Neumayer, and Unser]{goujon2024learning}
Alexis Goujon, Sebastian Neumayer, and Michael Unser.
\newblock Learning weakly convex regularizers for convergent
  image-reconstruction algorithms.
\newblock \emph{SIAM Journal on Imaging Sciences}, 17\penalty0 (1):\penalty0
  91--115, 2024.
\newblock \doi{10.1137/23M1565243}.

\bibitem[Goujon et~al.(2026)Goujon, Neumayer, Ducotterd, and
  Unser]{goujon2026data}
Alexis Goujon, Sebastian Neumayer, Stanislas Ducotterd, and Michael Unser.
\newblock Data-driven regularization with weak convexity for robust image
  reconstruction.
\newblock \emph{SIAM Review}, 68\penalty0 (3):\penalty0 611--634, 2026.
\newblock \doi{10.1137/26M1886638}.

\bibitem[Ducotterd and Unser(2026)]{ducotterd2025multivariate}
Stanislas Ducotterd and Michael Unser.
\newblock Multivariate fields of experts for convergent image reconstruction.
\newblock \emph{IEEE Transactions on Computational Imaging}, 12:\penalty0
  827--838, 2026.
\newblock \doi{10.1109/TCI.2026.3685412}.

\bibitem[Barbu(2009)]{barbu2009training}
Adrian Barbu.
\newblock Training an active random field for real-time image denoising.
\newblock \emph{IEEE Transactions on Image Processing}, 18\penalty0
  (11):\penalty0 2451--2462, 2009.
\newblock \doi{10.1109/TIP.2009.2028254}.

\bibitem[Schmidt and Roth(2014)]{schmidt2014shrinkage}
Uwe Schmidt and Stefan Roth.
\newblock Shrinkage fields for effective image restoration.
\newblock In \emph{IEEE Conference on Computer Vision and Pattern Recognition
  (CVPR)}, pages 2774--2781, 2014.
\newblock \doi{10.1109/CVPR.2014.349}.

\bibitem[Chen and Pock(2017)]{chen2017trainable}
Yunjin Chen and Thomas Pock.
\newblock Trainable nonlinear reaction diffusion: A flexible framework for fast
  and effective image restoration.
\newblock \emph{IEEE Transactions on Pattern Analysis and Machine
  Intelligence}, 39\penalty0 (6):\penalty0 1256--1272, 2017.
\newblock \doi{10.1109/TPAMI.2016.2596743}.

\bibitem[Robbins(1956)]{robbins1956empirical}
Herbert Robbins.
\newblock An empirical {B}ayes approach to statistics.
\newblock In \emph{Proceedings of the Third Berkeley Symposium on Mathematical
  Statistics and Probability}, volume~1, pages 157--163. University of
  California Press, 1956.

\bibitem[Miyasawa(1961)]{miyasawa1961empirical}
Koichi Miyasawa.
\newblock An empirical {B}ayes estimator of the mean of a normal population.
\newblock \emph{Bulletin of the International Statistical Institute},
  38:\penalty0 181--188, 1961.

\bibitem[Efron(2011)]{efron2011tweedie}
Bradley Efron.
\newblock {T}weedie's formula and selection bias.
\newblock \emph{Journal of the American Statistical Association}, 106\penalty0
  (496):\penalty0 1602--1614, 2011.
\newblock \doi{10.1198/jasa.2011.tm11181}.

\bibitem[Vincent(2011)]{vincent2011connection}
Pascal Vincent.
\newblock A connection between score matching and denoising autoencoders.
\newblock \emph{Neural Computation}, 23\penalty0 (7):\penalty0 1661--1674,
  2011.

\bibitem[Zach et~al.(2024)Zach, Kobler, Chambolle, and Pock]{zach2024product}
Martin Zach, Erich Kobler, Antonin Chambolle, and Thomas Pock.
\newblock Product of {G}aussian mixture diffusion models.
\newblock \emph{Journal of Mathematical Imaging and Vision}, 66\penalty0
  (4):\penalty0 504--528, 2024.
\newblock \doi{10.1007/s10851-024-01180-3}.

\bibitem[Luisier et~al.(2007)Luisier, Blu, and Unser]{luisier2007new}
Florian Luisier, Thierry Blu, and Michael Unser.
\newblock A new {SURE} approach to image denoising: Interscale orthonormal
  wavelet thresholding.
\newblock \emph{IEEE Transactions on Image Processing}, 16\penalty0
  (3):\penalty0 593--606, 2007.
\newblock \doi{10.1109/TIP.2007.891064}.

\bibitem[Blu and Luisier(2007)]{blu2007sure}
Thierry Blu and Florian Luisier.
\newblock The {SURE-LET} approach to image denoising.
\newblock \emph{IEEE Transactions on Image Processing}, 16\penalty0
  (11):\penalty0 2778--2786, 2007.
\newblock \doi{10.1109/TIP.2007.906002}.

\bibitem[Hel-Or and Shaked(2008)]{helor2008discriminative}
Yacov Hel-Or and Doron Shaked.
\newblock A discriminative approach for wavelet denoising.
\newblock \emph{IEEE Transactions on Image Processing}, 17\penalty0
  (4):\penalty0 443--457, 2008.
\newblock \doi{10.1109/TIP.2008.917204}.

\bibitem[Raphan and Simoncelli(2008)]{raphan2008optimal}
Martin Raphan and Eero~P. Simoncelli.
\newblock Optimal denoising in redundant representations.
\newblock \emph{IEEE Transactions on Image Processing}, 17\penalty0
  (8):\penalty0 1342--1352, 2008.
\newblock \doi{10.1109/TIP.2008.925392}.

\bibitem[Simoncelli and Adelson(1996)]{simoncelli1996noise}
Eero~P. Simoncelli and Edward~H. Adelson.
\newblock Noise removal via {B}ayesian wavelet coring.
\newblock In \emph{Proceedings of the 3rd IEEE International Conference on
  Image Processing}, volume~1, pages 379--382, 1996.
\newblock \doi{10.1109/ICIP.1996.559512}.

\bibitem[Arbel{\'a}ez et~al.(2011)Arbel{\'a}ez, Maire, Fowlkes, and
  Malik]{arbelaez2011contour}
Pablo Arbel{\'a}ez, Michael Maire, Charless Fowlkes, and Jitendra Malik.
\newblock Contour detection and hierarchical image segmentation.
\newblock \emph{IEEE Transactions on Pattern Analysis and Machine
  Intelligence}, 33\penalty0 (5):\penalty0 898--916, 2011.
\newblock \doi{10.1109/TPAMI.2010.161}.

\bibitem[Martin et~al.(2001)Martin, Fowlkes, Tal, and
  Malik]{martin2001database}
David Martin, Charless Fowlkes, Doron Tal, and Jitendra Malik.
\newblock A database of human segmented natural images and its application to
  evaluating segmentation algorithms and measuring ecological statistics.
\newblock In \emph{IEEE International Conference on Computer Vision (ICCV)},
  volume~2, pages 416--423, 2001.
\newblock \doi{10.1109/ICCV.2001.937655}.

\bibitem[Bredies et~al.(2010)Bredies, Kunisch, and Pock]{bredies2010total}
Kristian Bredies, Karl Kunisch, and Thomas Pock.
\newblock Total generalized variation.
\newblock \emph{SIAM Journal on Imaging Sciences}, 3\penalty0 (3):\penalty0
  492--526, 2010.
\newblock \doi{10.1137/090769521}.

\bibitem[Unser(1986)]{unser1986local}
Michael Unser.
\newblock Local linear transforms for texture measurements.
\newblock \emph{Signal Processing}, 11\penalty0 (1):\penalty0 61--79, 1986.
\newblock \doi{10.1016/0165-1684(86)90095-2}.

\bibitem[Daugman(1985)]{daugman1985uncertainty}
John~G. Daugman.
\newblock Uncertainty relation for resolution in space, spatial frequency, and
  orientation optimized by two-dimensional visual cortical filters.
\newblock \emph{Journal of the Optical Society of America A}, 2\penalty0
  (7):\penalty0 1160--1169, 1985.
\newblock \doi{10.1364/JOSAA.2.001160}.

\bibitem[Lyu and Simoncelli(2009)]{lyu2009nonlinear}
Siwei Lyu and Eero~P. Simoncelli.
\newblock Nonlinear extraction of independent components of natural images
  using radial {G}aussianization.
\newblock \emph{Neural Computation}, 21\penalty0 (6):\penalty0 1485--1519,
  2009.

\bibitem[Zhang et~al.(2017)Zhang, Zuo, Chen, Meng, and Zhang]{zhang2017beyond}
Kai Zhang, Wangmeng Zuo, Yunjin Chen, Deyu Meng, and Lei Zhang.
\newblock Beyond a {G}aussian denoiser: Residual learning of deep {CNN} for
  image denoising.
\newblock \emph{IEEE Transactions on Image Processing}, 26\penalty0
  (7):\penalty0 3142--3155, 2017.

\end{thebibliography}
\end{document}